\pdfoutput=1
\documentclass{article}

\usepackage{microtype}
\usepackage{graphicx}
\graphicspath{{figs/}}
\usepackage{subfigure}
\usepackage{booktabs}
\usepackage{enumitem}
\usepackage{amsmath}
\usepackage{amssymb}
\usepackage{xcolor}
\usepackage{hyperref}

\usepackage[accepted]{mlsys2025}
\makeatletter\renewcommand{\Notice@String}{Preprint. Under review.}\makeatother
\hypersetup{pdfsubject={}}

\usepackage[font=footnotesize,labelfont=sl,labelsep=period,skip=16pt]{caption}
\mlsystitlerunning{StreamPart: Pipeline Partitioning for Streaming Video Diffusion}

\newcommand{\Tstable}{T_{\mathrm{stable}}}

\newcommand{\fplay}{f_{\mathrm{play}}}
\newcommand{\fout}{f_{\mathrm{out}}}
\newcommand{\fmax}{f_{\max}}



\begin{document}

\twocolumn[
\mlsystitle{StreamPart: Fine-Grained and Dynamic Pipeline Partitioning\texorpdfstring{\\}{} for Multi-GPU Streaming Video Diffusion}

\mlsyssetsymbol{equal}{*}

\begin{mlsysauthorlist}
\mlsysauthor{Han Meng}{ucm}
\mlsysauthor{Hexiao Duan}{ucm}
\mlsysauthor{Jiakun Fan}{vt}
\mlsysauthor{Yuxuan Xia}{nyu}
\mlsysauthor{Guoying Zhu}{ucm}
\mlsysauthor{Dong Li}{ucm}
\end{mlsysauthorlist}

\mlsysaffiliation{ucm}{University of California, Merced}
\mlsysaffiliation{vt}{Virginia Polytechnic Institute and State University}
\mlsysaffiliation{nyu}{New York University Shanghai}

\mlsyscorrespondingauthor{Dong Li}{dli35@ucmerced.edu}

\mlsyskeywords{Video Diffusion, Streaming Inference, Serving Systems, Performance Modeling, Pipeline Parallelism}

\vskip 0.3in

\begin{abstract}
Autoregressive video diffusion models can transform live video chunk by chunk.
A live stream sets two requirements: the output rate must be at least the playback rate, and playback should start as early as possible and never stall.
Existing systems such as StreamDiffusionV2 use pipeline parallelism for multi-GPU inference, but they partition the model only between diffusion-transformer blocks, so the VAE's large share of each step limits their scalability.
They also do not address the large pipeline bubbles that a static partition causes during startup, when the workload changes from step to step.
We present StreamPart, a planner and runtime for streaming video diffusion.
It achieves scalable throughput through fine-grained partitioning, and a fast start through dynamic pipeline partitioning that adapts to the changing startup workload.
We also identify a trade-off between throughput and the earliest stall-free stable start.
StreamPart's planner derives the Pareto frontier of the two metrics to provide different startup speeds for different playback rates. We evaluate StreamPart on the 1.3B and 14B StreamDiffusionV2 models with two to eight A100 or H100 GPUs. Against StreamDiffusionV2, it improves throughput by up to $2.9\times$ and lowers the earliest stall-free stable start by 72--95\%, with dynamic pipeline partitioning alone lowering it by up to 30\% relative to a static partition.
\end{abstract}
]

\printAffiliationsAndNotice{}

\section{Introduction}
\label{sec:intro}

Video diffusion has become streaming. Autoregressive models, many of them distilled from bidirectional ones,
generate a video chunk by chunk, and each chunk is generated in a few denoising steps over a KV cache of the chunks before it~\cite{causvid,selfforcing,magi1,apt2}. In those models, the output can follow a live input. StreamDiffusionV2~\cite{streamdiffusionv2} is a salient example: using one or several GPUs, it generates video from a live camera feed.

A live stream for video diffusion sets two requirements, its service-level objective (SLO). %
First, the output rate $\fout$ must be at least the playback rate $\fplay$, both in frames per second (fps). Otherwise the output lags the input. %
Second, playback should start as early as possible and never stall. Never stalling is the no-rebuffering condition of video streaming~\cite{startup-buffer}. The earliest stall-free stable start, $\Tstable$, is the time from which every chunk arrives before its frames are due. Streaming video diffusion systems report the time to the first frame, but the first frame can appear long before stall-free playback is possible. For example, StreamDiffusionV2 shows its first frame $0.5$--$2.5$\,s after a stream begins, before its pipeline fills, and playback that never stalls can begin only $2.3$--$25$\,s after the start.

\begin{figure}[t]
\centering
\includegraphics[width=\linewidth]{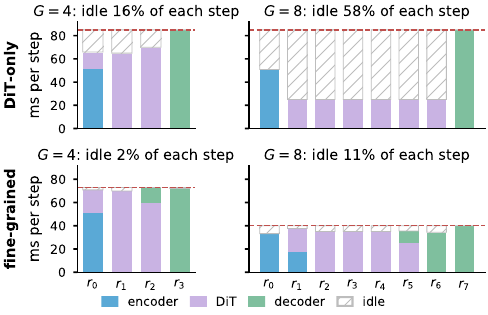}
\caption{Work per GPU in one steady step of 1.3B on four and eight H100s, from the profile. Top: the best partition that cuts only between DiT blocks. Bottom: the fine-grained partition with the shortest step.}
\label{fig:bubble}
\end{figure}

A high playback rate needs several GPUs. Sequence parallelism, the default for
bidirectional models, suits a stream poorly. A chunk is short, one latent frame or $1560$ diffusion-transformer (DiT)
tokens at 480p, and splitting so few tokens across GPUs costs more in attention communication than it gains in compute (\S\ref{sec:bg:anatomy}). StreamDiffusionV2 therefore pipelines the
DiT's blocks across GPUs, so that a chunk moves one GPU per step, and batches chunks at different denoising steps into one forward~\cite{streamdiffusion}. With the 1.3B StreamDiffusionV2 model, however, its throughput does not increase beyond four GPUs:
at 480p it reaches $40$\,fps on four H100s and $41$ on eight. The cause is the variational autoencoder (VAE). Its encoder and decoder together take
nearly half of a step's work. StreamDiffusionV2 cuts only between DiT blocks, so the encoder sits whole on the first GPU and the decoder whole on the last. With four or more GPUs, the decoder's GPU sets the length of every step while the other GPUs wait; with
eight GPUs, the GPUs idle for $58\%$ of each step on average (Fig.~\ref{fig:bubble}, top).

Every stream also begins with a startup phase, in which the pipeline fills. A chunk enters in each step and passes through the DiT once per denoising step, so the first chunk is delivered only after several steps. Until then, every step carries less work than a
steady step: fewer chunks in the batch and no decoding. A partition balanced for the steady step is therefore unbalanced in every startup step. On four H100s, even when the partition also cuts inside the VAE, the GPU that holds the encoder is the busiest in every startup step and sets the length of each step; two GPUs idle for $32\%$ and $49\%$ of the startup phase, and the GPU that holds the decoder idles for all of
it. Cutting the chain more finely does not help, because the work of the startup steps changes from step to step.

The two requirements also favor different partitions. The number of startup steps depends on the partition's structure: how many GPUs hold DiT blocks, and whether the
encoder and the decoder each have a GPU of their own. The structure with the highest output
rate $\fout$ is usually not the one with
the shortest startup, and a smaller batch of chunks can start sooner still, at a lower $\fout$. No single partition is best on both metrics: $\fout$ and $\Tstable$ trade off across
partitions, and which partition is best for a stream depends on its playback rate. A system that keeps only one partition per setting therefore starts a stream whose playback rate is below the highest sustainable one later than it could.

StreamPart is a planner and a runtime for this two-stage goal. For the
steady state, it partitions the whole chain of encoder modules, DiT blocks and decoder modules
into one contiguous segment per GPU by a min--max dynamic program. It keeps not one partition but one
candidate per structure, at every chunk
size and batch size, because the structure sets how the stream starts. For the startup
phase, it changes the partition from step to step: each startup step gets a partition matched
to its work, and a switch step then brings every chunk in flight to the state the steady
partition expects. We introduce three rules that keep the
computation identical to that of static partitioning, the same partition in every step. We also introduce a beam search over a
simulation of the startup; it finds the startup partitions of every candidate and lowers its $\Tstable$
while leaving its $\fout$ unchanged. The candidates of one GPU count and number of denoising
steps form a plan table, which keeps the Pareto frontier of $\fout$ against $\Tstable$. A
stream looks up its table, keeps the entries whose $\fout$ meets its $\fplay$ with a margin, and
runs the one with the smallest $\Tstable$.

This paper makes the following contributions:
\begin{itemize}
\item The identification of a trade-off between the two stages of the streaming SLO,
$\fout$ and $\Tstable$: the structure and batch size with the highest $\fout$ usually do not give the
lowest $\Tstable$, so no single partition is best for every playback rate
(\S\ref{sec:planner}).
\item Fine-grained partitioning of the whole chain by a steady-state planner, and plan tables
that keep the Pareto frontier of $\fout$ against $\Tstable$ (\S\ref{sec:steady}).
\item Dynamic pipeline partitioning of the startup phase, with rules that keep the computation
unchanged and a startup planner (\S\ref{sec:startup}).
\item An evaluation of the 1.3B and 14B StreamDiffusionV2 models on A100 and H100 machines
with two to eight GPUs. Against StreamDiffusionV2, StreamPart improves throughput by up to
$2.9\times$ and lowers $\Tstable$ by $72$--$95\%$; dynamic pipeline partitioning by itself starts a stream up to
$30\%$ earlier than a static partition (\S\ref{sec:eval}).
\end{itemize}

\section{Background and Motivation}
\label{sec:background}

\subsection{From Bidirectional to Streaming Video Diffusion}
\label{sec:bg:anatomy}

\paragraph{Autoregressive video diffusion.}
Video diffusion models such as Wan~\cite{wan} generate a clip of fixed length with a
bidirectional DiT. The DiT attends across all of the clip's frames, tens of thousands of
tokens at 480p, and multi-GPU inference splits these tokens across
GPUs~\cite{usp,ringattention,xdit}. CausVid~\cite{causvid} converts such a model into an
autoregressive generator, and later models share its structure~\cite{selfforcing,magi1,apt2}.
The video becomes a sequence of chunks of a few frames each; a chunk attends to itself and
reads earlier chunks from a KV cache, and distillation cuts each chunk to a few denoising
steps. Each forward then covers one chunk's tokens, a frame can leave as soon as its chunk is
decoded, and generation can follow a live input.

\paragraph{Stream batch and pipeline parallelism.}
StreamDiffusionV2~\cite{streamdiffusionv2} serves Wan~2.1 distilled by CausVid as a live
video-to-video stream: frames from a camera are encoded by the Wan~2.1 VAE, denoised by the DiT
and decoded. It runs the
autoregressive model with two mechanisms, the stream batch of
StreamDiffusion~\cite{streamdiffusion} and pipeline parallelism across GPUs, and both
follow from the chunk size. The time to the first frame includes buffering a whole chunk
of input and processing it, so StreamDiffusionV2 keeps chunks short. A chunk of $\ell$
latent frames encodes $4\ell$ pixel frames and is $1560\ell$ DiT tokens at 480p, and the
shortest the Wan~2.1 VAE allows is $\ell{=}1$. The first chunk holds a single frame. A forward over $1560$ tokens has an arithmetic
intensity of $0.84$ of the H100 ridge, on the memory-bound side. Sequence parallelism splits
these tokens across GPUs, which lowers each GPU's intensity further, and it adds attention
communication that StreamDiffusionV2 measures at $20$--$40\times$ the activation transfer of
pipeline parallelism.

Pipeline parallelism instead cuts the DiT's blocks (30 in the 1.3B StreamDiffusionV2 model) into contiguous
segments, one per GPU, on consecutive GPUs $r_0, r_1, \dots, r_{G-1}$. A chunk moves one GPU
per \emph{step}: in each step, every GPU runs its segment on the chunk it holds and passes the
result on, so the GPUs work on different chunks concurrently. The stream supplies an
unbounded sequence of short chunks to keep every GPU busy, and each GPU processes every token
of its chunk, so its intensity stays the same as $G$ grows.

The stream batch raises that intensity. One forward carries chunks at different
denoising steps in its batch dimension: each batch slot, a \emph{lane}, holds one chunk,
and the lane at step $d$ carries step $d$'s timestep embedding over the same weights. A
forward over $b$ lanes thus computes the same function as $b$ separate forwards and loads
each weight once for $b$ times the tokens. The stream batch holds one chunk per denoising
step, so $b$ is at most the number of denoising steps $n$; with $b{=}n$ every forward finishes
one chunk and admits a new one. Distilled autoregressive models commonly use $n{=}4$; four lanes then carry $6240$ tokens
and bring the forward close to the compute roof.

\subsection{A Two-Stage SLO}
\label{sec:bg:slo}

\paragraph{Throughput.}
Frames must be shown at a playback rate $\fplay$ set by the application; in video-to-video
generation it equals the rate at which input frames arrive. Once the system reaches steady state, it
delivers frames at an output rate $\fout$, and it must sustain $\fout \ge \fplay$.
Otherwise the output falls further behind playback with every chunk, and playback stalls
however long the viewer waited before it began.

\paragraph{Startup.}
Once $\fout \ge \fplay$ holds, the viewer should wait as little as possible before playback
starts, and playback should never stall afterwards. An autoregressive model shows its first
frame after one chunk, yet the first frame does not mark the start of stable playback:
playback that begins with the first chunk stalls if the second chunk arrives after the first
chunk's frames have played. Time to first frame, the startup metric that streaming video diffusion systems
report, misses this stall. We measure startup by $\Tstable$, the earliest time from which
playback never stalls. Let $T(c_k)$ be the time chunk $c_k$ is delivered and $N_k$ the
number of frames in $c_1,\dots,c_k$. Playback that starts at time $S$ shows the first frame
of $c_k$ at $S + N_{k-1}/\fplay$, so it never stalls if and only if
$T(c_k) \le S + N_{k-1}/\fplay$ for every $k$, the no-rebuffering condition of video
streaming~\cite{startup-buffer}. The earliest such start is
\begin{equation}
\Tstable \;=\; \max_{k}\Big[\, T(c_k) - \frac{N_{k-1}}{\fplay} \,\Big].
\label{eq:tstable}
\end{equation}

\subsection{Two Sources of Pipeline Bubbles}
\label{sec:bg:motivation}

\paragraph{Partition granularity.}
A pipeline runs at the pace of its most loaded GPU: each step lasts as long as that GPU's
work, and every other GPU idles for the difference, a pipeline bubble. The best
partition therefore gives every GPU an equal share of the work, $1/G$ of a step. With
$n{=}b{=}4$ and $\ell{=}1$ (the setting of Fig.~\ref{fig:bubble}), the encoder is $18\%$ of a
steady step's work, the DiT $52\%$ and the decoder $30\%$. A partition that cuts only between
DiT blocks, as StreamDiffusionV2's does, keeps the encoder whole on the first GPU and the
decoder whole on the last. From four GPUs on, $1/G$ falls below the decoder's share: the
decoder's GPU sets the step, adding GPUs does not shorten it, and each added GPU only thins
out the DiT's share per GPU. At $G{=}4$ the GPUs idle for $16\%$ of each step. At $G{=}8$ the GPUs that hold DiT
blocks finish within the first third of the step, and the idle share is $58\%$
(Fig.~\ref{fig:bubble}, top).

\begin{figure}[t]
\centering
\includegraphics{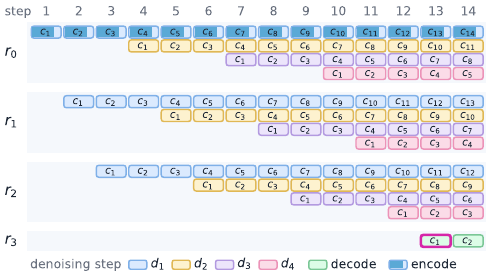}
\caption{The startup phase on four GPUs ($n{=}4$, $\ell{=}1$). A chip is a chunk, colored by
its denoising step.}
\label{fig:startup}
\end{figure}

\begin{figure*}[t]
\centering
\includegraphics{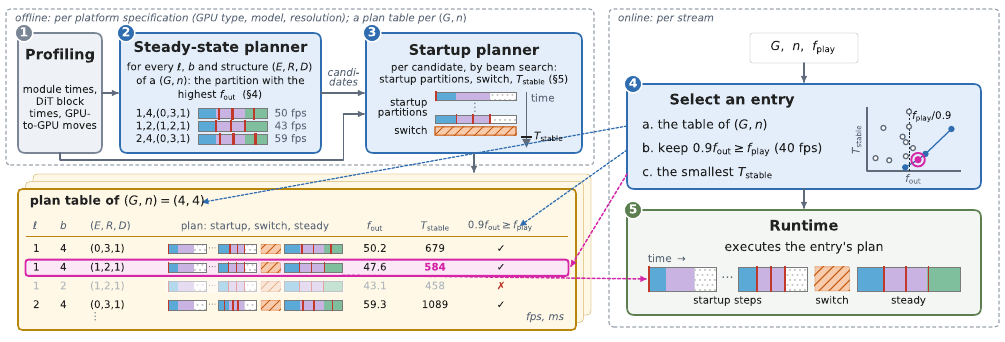}
\caption{StreamPart overview.}
\label{fig:overview}
\end{figure*}

\paragraph{Time-varying workload.}
A chunk is encoded once, runs through the whole DiT once per denoising step, $n$ times in
all, and is decoded after its last denoising step. The stream batch keeps chunks at every
denoising step in flight, so a stream begins with a startup phase in which the pipeline
fills. Fig.~\ref{fig:startup} traces this phase on four GPUs under the DiT-only partition of
Fig.~\ref{fig:bubble} (top left): $r_0$ holds the encoder and DiT blocks 1--3, $r_1$ blocks
4--16, $r_2$ blocks 17--30, and $r_3$ the decoder. In step $s$, $r_0$ encodes chunk $c_s$
and starts its first denoising step. A chunk passes through $r_0$--$r_2$ once per denoising
step, and each time its batch returns to $r_0$ the chunk entering there joins it, so the
batch gains one lane per pass and the DiT's work grows from step to step. The first chunk
finishes its last denoising step in step 12 and is decoded on $r_3$ in step 13. The static
partition is balanced for the steady workload and is applied to the startup phase unchanged.
GPU $r_3$ idles until step 13. The encoder runs in every step, so $r_0$ stays near its steady
load and bounds nearly every step while the other GPUs wait. The work of a startup step differs from the steady step's and changes from step to step. A
partition balanced for the steady step is therefore unbalanced in every startup step.

\section{StreamPart Overview}
\label{sec:overview}

Fig.~\ref{fig:overview} shows StreamPart, which serves a stream of an autoregressive video
diffusion model on $G$ GPUs for the two-stage SLO. Offline, a
platform specification (GPU type, model and resolution) is profiled once (box 1): the time
of each VAE module and DiT block, and the cost of moving data between GPUs. From
the profile, for every GPU count $G$ and number of denoising steps $n$, the steady-state
planner (box 2, \S\ref{sec:steady}) partitions the whole encode--DiT--decode chain and
emits a set of candidate partitions. The startup planner (box 3, \S\ref{sec:startup}) gives
every candidate a startup plan. Together they fill the plan table of $(G, n)$. At runtime, a stream arrives with a playback rate $\fplay$. From the table of its
$(G, n)$, it keeps the entries whose $\fout$ exceeds $\fplay$ by a margin for the planner's error
and takes the one with the smallest $\Tstable$ (box 4); the runtime then executes that entry's plan (box 5).

An entry of a table is keyed by a chunk size $\ell$, a batch size $b\le n$ and a structure
$(E, R, D)$: the numbers of GPUs that hold only encoder modules, DiT blocks, and only decoder
modules. The entry holds a whole plan, the partition of each startup step, the switch step
and the steady partition, with its $\fout$ and $\Tstable$. For every $\ell$, $b$ and
structure, the steady-state planner keeps the partition with the highest $\fout$. It keeps
one candidate per structure, rather than one per table, because the partition with the
highest $\fout$ is not necessarily the one that starts fastest. The startup planner lowers
each candidate's $\Tstable$ by beam search and leaves its $\fout$ unchanged. Entries trade $\fout$ against $\Tstable$, and a table keeps only its Pareto
frontier. The model's computation is unchanged under every plan.

\section{Steady State: Fine-Grained Partitioning and Plan Table}
\label{sec:steady}

In steady state every step repeats the same work, so $\fout$ is set by the length of a
step.

\subsection{Partitioning the Whole Chain}
\label{sec:period}

\paragraph{The chain of modules.} StreamPart partitions the whole chain of a chunk's work
over the $G$ GPUs: the encoder's modules, the DiT's blocks, and the decoder's modules. A
partition cuts the chain at $G{-}1$ module boundaries into contiguous segments, one per GPU,
and every chunk traverses the segments in chain order. Boundaries may fall inside the encoder and decoder, because a module boundary of the Wan~2.1 VAE carries only the activation. Every residual connection lies inside one module, and each causal convolution keeps its temporal
cache in its own module, on that module's GPU.

\paragraph{The work of a step.} A balanced partition equalizes the work of one step, and the
three parts of the chain do different amounts of it. In a steady step the DiT runs one
forward over a batch of $b$ chunks, each at a different denoising step, so each DiT block
processes $b$ chunks. The encoder and decoder run on one chunk at a time: a chunk is
encoded when it enters the pipeline and decoded after its $n$-th denoising step. Each step
advances the $b$ chunks of the batch by one denoising step, so one chunk enters and one
completes every $k=n/b$ steps. Every VAE module therefore processes one chunk every $k$
steps, and its work on that chunk is spread over them: a chunk is encoded in the $k$ steps
before it enters the DiT and decoded in the $k$ steps after its last denoising step. Per step, a DiT block
carries the work of $b$ chunks and a VAE module $1/k$ of one chunk's. Writing
$\mathcal{R}_r$, $\mathcal{E}_r$ and $\mathcal{D}_r$ for the DiT blocks, encoder modules
and decoder modules on GPU $r$, its time per step is
\begin{equation}
w_r = \sum_{i\in\mathcal{R}_r} t_i(m)
\;+\; \frac{1}{k}\Big[ \sum_{i\in\mathcal{E}_r} e_i + \sum_{i\in\mathcal{D}_r} d_i \Big],
\label{eq:wr}
\end{equation}
where $t_i(m)$ is DiT block $i$'s time for a forward over $m=b\ell$ latents on one GPU, and
$e_i$ and $d_i$ are module $i$'s encode and decode times for a chunk of $\ell$ latents, all
measured offline by profiling.

\paragraph{Step time and $\fout$.} A block's time depends on $b$ and $\ell$ only through
$m$, because the chunk size does not change what the model computes. StreamPart applies a
frame-causal mask inside a chunk to keep the computational semantics of StreamDiffusionV2
unchanged: a forward over $\ell$ latents computes the same function as $\ell$ forwards over
one latent each. A
step lasts as long as the slowest GPU, and a chunk of $4\ell$ frames completes every $k$
steps, so
\begin{equation}
T_{\mathrm{step}} = \max_{r<G} w_r,
\qquad
\fout = \frac{4\ell}{k\,T_{\mathrm{step}}}.
\label{eq:slot}
\end{equation}
Sending a boundary's activation over NVLink, at most $292.5$\,MiB per latent at 480p, takes
about a millisecond and overlaps with the next step's computation, so the transfer does not
enter $w_r$.

\paragraph{Boundaries inside the VAE.} Cutting inside the encoder and the decoder removes
the first source of pipeline bubbles: the floor under a step is
no longer the decoder's share of the work, $30\%$, but the largest single module, $4\%$.
Fig.~\ref{fig:bubble} (bottom) shows the partition with the shortest step. At $G{=}4$ it keeps the encoder whole and splits the decoder across
two GPUs, and the GPUs idle for $2\%$ of each step instead of $16\%$. At $G{=}8$ it splits
both the encoder and the decoder, and the idle time falls from $58\%$ to $11\%$.

\subsection{Steady-State Planner and Plan Table}
\label{sec:planner}
\label{sec:knobs}

The planner keeps a candidate for every key of a table: the partition
with the shortest step for that chunk size $\ell$, batch size $b$ and structure $(E, R, D)$.
For one key, the structure fixes the part of the
chain each segment lies in: the first $E$ segments inside the encoder, the next $R$ each
holding DiT blocks, the last $D$ inside the decoder. With $G{=}4$, the partition of
Fig.~\ref{fig:bubble} (bottom) has structure $(0, 3, 1)$. Eq.~\eqref{eq:wr} gives every module of the chain a weight per step, and the
partition with the shortest step is a min--max partition of the chain into $G$ contiguous
segments of that structure. A dynamic program over the number of segments used and the
number of modules covered finds it exactly, in $O(N^2G)$ time for the $N{=}72$ modules of
the 1.3B StreamDiffusionV2 model ($82$ for 14B), which takes milliseconds. The entry gets this partition and
its $\fout$ from Eq.~\eqref{eq:slot}; the startup planner adds the
rest.

An entry's $\ell$, $b$ and structure each move its $\fout$ and its $\Tstable$. The chunk
size and the batch size act on $\fout$ through the forward's $m = b\ell$ latents. More
latents per forward raise the DiT's arithmetic intensity and move the forward right on the
roofline, so $\fout$ rises with $\ell$ and with $b$ until the
forward reaches the compute roof and $\fout$ saturates. Their effects on the startup phase differ. A larger $\ell$
lengthens every step, and with it the startup phase. A smaller $b$ shortens every step,
since its forward covers fewer lanes, but adds steps: a chunk still passes the DiT's GPUs once
per denoising step, and its encoding and decoding each spread over $k$ steps instead of
one. The structure sets the
number of startup steps, since a chunk passes the $R$ GPUs of the DiT $n$ times. The fewer
GPUs hold the DiT, the fewer steps, but each step is longer, so fewer steps do not always
mean a lower $\Tstable$. The structures also differ in the $\fout$ they reach, since each limits where
the cuts can fall. No single knob orders both metrics.

An entry that another entry dominates, with a higher $\fout$ and a lower $\Tstable$, can
never be chosen, whatever $\fplay$ a stream brings. Once the startup planner has priced
every candidate's $\Tstable$, the table therefore keeps only the
entries that no other entry dominates, its Pareto frontier.

\section{Startup: Dynamic Partitioning}
\label{sec:startup}

As the steady-state planner leaves it, every entry of a table starts under static
partitioning: its steady partition runs from the empty pipeline on, and the startup phase
that fills the pipeline sets its $\Tstable$.

\begin{figure*}[t]
\centering
\includegraphics{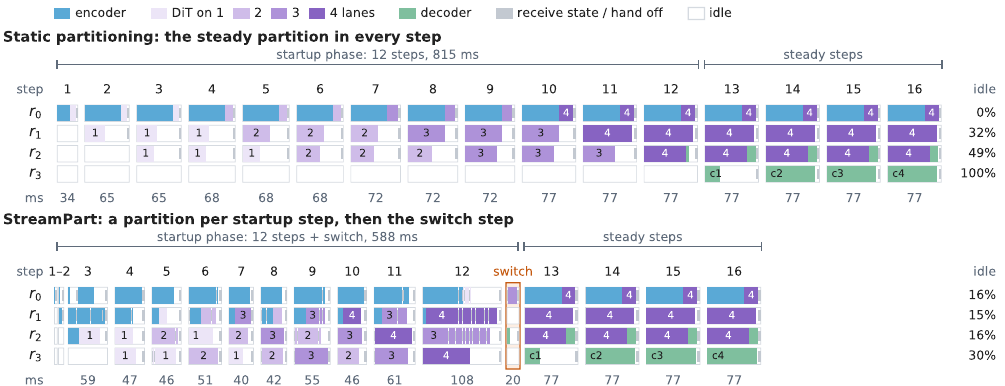}
\caption{Startup of 1.3B on four H100s ($n{=}4$, $\ell{=}1$), from the startup planner's model, on
one time scale. Top: static partitioning. Bottom: StreamPart's startup plan. Each column
is one step (time below, in ms; steps 1 and 2 share one at the bottom); a number in a DiT bar is its batch's lanes, and $c_k$
marks the $k$-th delivery. Right: each GPU's idle time as a share of the startup phase.}
\label{fig:gantt}
\end{figure*}

\subsection{Startup Pipeline Bubbles under Static Partitioning}
\label{sec:startup:phase}

With $b{=}n$, a chunk enters in every step, and in step $s$ GPU $r_i$ works on the batch
that entered in step $s{-}i$, as in steady state. With structure $(E,R,D)$, a chunk spends
$E$ steps in the encoder, passes the $R$ GPUs of the DiT once per denoising step, and is
delivered $D$ steps after its last. The first $T_f = E + nR + D - 1$ steps, the startup
phase, therefore deliver nothing. From step $T_f{+}1$ on, every batch holds $n$ lanes, the
encoder and the decoder each process one chunk, and every step delivers one. The partitions of
Fig.~\ref{fig:startup} and Fig.~\ref{fig:bubble} (bottom) at $G{=}4$ have structure
$(0,3,1)$, so $T_f{=}12$.

Fig.~\ref{fig:gantt} (top) times static
partitioning with the fine-grained partition, in which $r_2$ also holds the first 12
decoder modules. Each step lasts as long as its slowest GPU, so the startup phase lasts the
sum of these maxima, $815$\,ms, and in every step the other GPUs idle for the difference.
GPU $r_0$, which holds the encoder, is the slowest in every startup step and never idles.
GPUs $r_1$ and $r_2$ idle for $32\%$ and $49\%$ of the phase, and $r_3$, which holds only
decoder modules, for all of it. Chunk $c_1$ is one frame: $r_0$ encodes it in $22$\,ms, not $53$, and
$r_3$ decodes it in $22$\,ms, not $71$, in the first steady step.

\subsection{Dynamic Partitioning and the Switch Step}
\label{sec:startup:fp}

The work of a startup step differs from the steady step's and changes from step to step, so
each startup step should have a partition of its own. Rebalancing each step on its own, as
the steady-state planner balances a steady step, does not shorten the
startup: a batch runs its modules in order, so a GPU that takes over part of a batch waits for
the GPU before it to finish the rest. Each step still lasts as long as its longest batch, and
with the extra waits and transfers, such steps take $856$\,ms in the setting of
Fig.~\ref{fig:gantt}, against $815$\,ms under static partitioning. A step becomes shorter only if its work changes, so the partitions of
the startup steps have to move work from one step to another. This raises three questions:
how a batch continues once its GPU's segment has moved, what happens to the state a module
keeps, and how the startup phase returns to the steady partition. Together, the answers form
three rules of the runtime and a switch step.

\begin{figure}[t]
\centering
\includegraphics[width=\linewidth]{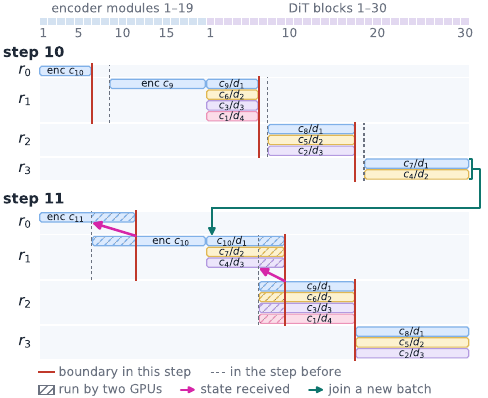}
\caption{Steps 10 and 11 of the startup plan of Fig.~\ref{fig:gantt}, along the model's
chain, with chips as in Fig.~\ref{fig:startup}.}
\label{fig:boundary}
\end{figure}

\paragraph{Moving boundaries.} The pipeline needs every batch to move one GPU per step and every
module to run once per batch, in chain order. Under static partitioning, both hold because
each GPU's segment begins where the previous GPU's ends. StreamPart keeps both with one rule. A
startup step sets only its boundaries, the module after which each GPU stops, and each GPU
starts where the previous GPU stopped one step earlier. A batch thus stays on one GPU within a
step, and what one GPU leaves of it runs on the next GPU in the next step. Any boundary may
move to any module from one step to the next. Fig.~\ref{fig:boundary} shows two consecutive
startup steps of the plan of Fig.~\ref{fig:gantt}. A GPU's piece is the set of modules it runs
in a step. In the figure, a piece starts at a dashed line, the boundary of the step before,
and ends at a solid line, the boundary of its own step. Where a
boundary stays, the two pieces beside it meet as under static partitioning. Where it moves
forward, they overlap: the two GPUs share the modules in between for that step, each running
them on its own batch. In step 11, $r_2$ runs DiT blocks 7--9 for the batch it continues
from $r_1$, and $r_1$ runs them for its new batch. Where a boundary moves back, the pieces
leave a gap: no GPU runs the modules in between in that step, and the GPU after the boundary
runs them in the next. Moving
a boundary thus moves work between neighboring GPUs and steps without adding any. A GPU
therefore keeps the weights of every module it runs in any step, not only those of its
steady segment.

\paragraph{Forming batches.} Moving boundaries also changes which GPUs hold the DiT's blocks, and with
it the GPU on which a batch starts the DiT. A new lane can therefore no longer join a batch
at a fixed GPU, as it does under static partitioning. Instead, a pass ends where a batch's
piece reaches the last DiT block, and its chunks with denoising steps left wait. The next
batch to start the DiT with a new chunk takes, for each later denoising step, the oldest
chunk waiting for it. Taking one chunk per denoising step keeps a batch's lanes on distinct
steps (\S\ref{sec:bg:anatomy}), and taking the oldest keeps the chunks in stream order.

\paragraph{Module state.} Modules keep state: a DiT block its KV rows, an encoder module its
temporal cache. A chunk reads the state that earlier chunks left in a module, so every
module runs the chunks in stream order, as under static partitioning. The state stays on the
GPU that last ran the module. A GPU that takes over the module first receives the state from
that GPU. When both GPUs run the module in the same step, the receive follows the sender's run. The
state rarely delays the receiving GPU: on a shared stretch, the sending GPU runs the modules
at the start of its piece and the receiving GPU at the end of its own. The receives are the
thin grey breaks inside the bars of Fig.~\ref{fig:gantt} (bottom).

\paragraph{The switch step.} From step $T_f{+}1$ on, StreamPart runs the candidate's
steady partition unchanged, and that step expects every chunk in flight where static
partitioning leaves it after step $T_f$. Without a switch step, step $T_f$ would have to
end in that state, which under the boundary rule means ending on the steady partition's
boundaries: one more step balanced for the steady workload rather than its own. StreamPart
instead lets step $T_f$ end anywhere short of that state and adds a switch step that
completes the difference. In the switch step, each chunk's remaining work runs on one GPU;
the states it needs move to that GPU before the step, and to the GPU that holds the module
in steady state after it. A plan whose step $T_f$ ends on the steady boundaries has an empty switch step, so
the switch step only widens the choice: it turns the end state from a constraint on step
$T_f$ into work priced like any other step's. Under the rules and the switch step, every
module still runs every chunk once, in stream order, on the same state, and lanes are
independent (\S\ref{sec:bg:anatomy}). The computation is therefore that of static
partitioning, and the output equals it up to bf16 rounding.

\subsection{Startup Planner}
\label{sec:startup:planner}

A startup plan consists of the boundaries of each of the $T_f$ startup steps and, for the
switch step, the GPU on which each chunk's remaining work runs. Its steps cannot be chosen
one at a time, since a step's boundaries change the work of the steps after it and what the
switch step has to complete. The startup planner therefore chooses the whole sequence to end
the switch step as early as possible. An earlier end lowers $\Tstable$ by the same amount.

\paragraph{Simulating a sequence.} A sequence is priced by simulating it from the profile.
Each GPU starts its piece of a step as soon as it has finished its previous step and the
piece's inputs have arrived: the batch's activation, the chunks it takes as lanes and the
states it receives. Each receive costs its transfer. At $b<n$ the VAE slices of a step
(\S\ref{sec:period}) are simulated like its other modules.

\paragraph{The pool of boundary sets.} A step's partition is a set of $G{-}1$ boundaries, of
which there are $57{,}155$ at $G{=}4$, and across the $T_f{=}12$ steps of
Fig.~\ref{fig:gantt} the sequences are too many to enumerate. The planner therefore restricts
every step to one pool. For each step and each structure $(E, R, D)$ of its partition, it
keeps the ten boundary sets with the shortest estimated length of that step; the union of
these, $486$ sets at $G{=}4$, is the pool every step draws from.

\begin{figure}[t]
\centering
\includegraphics[width=\linewidth]{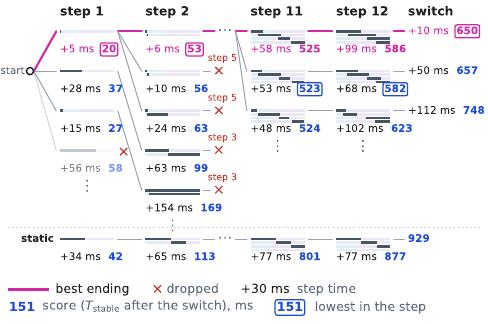}
\caption{The startup planner's search in the setting of Fig.~\ref{fig:gantt}: steps 1, 2, 11 and
12 and the switch step, a few of the kept sequences per step. A node is one step, with a row for each GPU that holds
a batch and the modules it runs; a cross marks the step in which a sequence's lineage ends.}
\label{fig:planner}
\end{figure}

\paragraph{Beam search.} The planner builds a plan step by step from the empty pipeline, as
a beam search over sequences of boundary sets. In each step, every kept sequence is extended
by every set in the pool, and the new step is simulated. What follows a step depends only on
the state it leaves, its boundaries and the GPUs' clocks, so extensions that reach the same
state are kept once. The
remaining extensions are ranked by a score. The score is the sequence's elapsed time plus a
lag term divided by $G$: the work by which its chunks in flight fall short of the positions
static partitioning gives them after the next step, counted negative for a chunk ahead of
its position. Of the sequences within $300$\,ms of the best score, the best $24$ are kept,
together with the best four of every structure. After step
$T_f$, each kept sequence is closed by its switch step, with every chunk's remaining work on
the GPU that runs the chunk in step $T_f$ under static partitioning, and is ranked by its
$\Tstable$. Fig.~\ref{fig:planner} draws four steps of the search behind the plan of
Fig.~\ref{fig:gantt}; the best ending does not have the best score in every step, as in
steps 11 and 12. Static partitioning is evaluated as well, so under the planner's model
a plan is never slower than it. The best plans are then refined by a local search that
replaces the boundaries of one step at a time and one that moves one chunk at a time to a
different GPU in the switch step. In the first steps of the fill, a batch has reached only the
first GPUs and the others idle; the plans the planner finds keep these steps short and move
their work into steps that more GPUs share. In the plan
of Fig.~\ref{fig:gantt} (bottom), $r_0$ runs only the first encoder module of $c_1$ in step 1,
$5$\,ms against $34$\,ms under static partitioning, and step 2 takes $9$\,ms. In step 3,
$r_0$, $r_1$ and $r_2$ encode $c_3$, $c_2$ and $c_1$ in parallel. The startup steps and the $20$\,ms switch step take $588$\,ms against
$815$\,ms, so every chunk is delivered $227$\,ms earlier. Over the phase, $r_0$ to $r_2$ idle
for $15$--$16\%$ of the time and $r_3$ for $30\%$. Of $r_3$'s $30$ points, $12$ are steps
1--3, before $c_1$ can reach it.

\paragraph{Cost and offline use.} The search is heuristic: the pool and the beam discard most
sequences unseen, so a better plan may exist. It takes seconds to tens of minutes per candidate, rising with the GPU count,
so the startup planner runs offline, over every candidate of
every table. Even a $(G, n)$ with no
table yet can serve a stream at once: the steady-state planner takes milliseconds, and the
stream runs its partition with static partitioning at startup, as later streams do until the
startup planner has filled the table.

\section{Evaluation}
\label{sec:eval}

\subsection{Experimental Setup}
\label{sec:eval:method}

\paragraph{Platforms.} Two single-node machines, each with two Intel Xeon Platinum CPUs and
eight GPUs on NVLink: A100-SXM4-80GB (third-generation NVLink) on one, H100-80GB-HBM3
(fourth-generation NVLink) on the other. Each machine is profiled once,
and its plan tables are built from its profile on a separate machine with two Intel Xeon
Gold 5318Y CPUs.

\paragraph{Models and input.} The 1.3B and 14B StreamDiffusionV2
models~\cite{streamdiffusionv2}: Wan~2.1~\cite{wan} made causal and few-step by
CausVid~\cite{causvid}. They generate video to video at $480{\times}832$ from frames read from a file.
Chunks hold one latent frame unless stated.

\paragraph{Configurations.} Two, four and eight GPUs, two and four denoising steps,
both machines and both models: 24 plan tables. A table holds one candidate per chunk size
$\ell \in \{1, 2, 4\}$, batch size $b \in \{1, 2, 4\}$ with $b \le n$, and structure.

\paragraph{Baselines.} Stock StreamDiffusionV2 runs from its released code on the same
machines and models. It partitions only the DiT. Static partitioning runs the entry's steady partition from the first step,
so it differs from StreamPart only in the startup phase.
StreamPart changes none of the model's computation, so its output is the same as that of
both baselines up to bf16 rounding (\S\ref{sec:startup:fp}).

\paragraph{Metrics.} $\fout$ is the output rate over the steady part of a run, and
$\Tstable$ is reported at $\fplay{=}\fout$, the highest playback rate an entry sustains. Input
does not delay the pipeline: a chunk's frames have arrived by the step that encodes it. Time
is measured from the first chunk's computation.

\subsection{Main Results}
\label{sec:eval:e2e}

\begin{table*}[t]
\caption{Each cell is one plan table, restricted to $\ell{=}1$: its highest $\fout$, $\fmax$, against stock
StreamDiffusionV2's; the $\fmax$ entry's $\Tstable$ under static and dynamic
partitioning, against StreamDiffusionV2's at its own $\fout$; and its lowest-$\Tstable$ entry. $\fout$ in fps,
$\Tstable$ in ms.}
\label{tab:main}
\centering
\footnotesize
\setlength{\tabcolsep}{3.4pt}
\begin{tabular}{@{}lllrrrrrrrrrrrrrr@{}}
\toprule
& & & \multicolumn{7}{c}{$n{=}2$} & \multicolumn{7}{c}{$n{=}4$} \\
\cmidrule(lr){4-10}\cmidrule(l){11-17}
& & & \multicolumn{2}{c}{$\fmax$} & \multicolumn{3}{c}{$\Tstable$ at $\fmax$} & \multicolumn{2}{c}{lowest $\Tstable$} &
\multicolumn{2}{c}{$\fmax$} & \multicolumn{3}{c}{$\Tstable$ at $\fmax$} & \multicolumn{2}{c}{lowest $\Tstable$} \\
\cmidrule(lr){4-5}\cmidrule(lr){6-8}\cmidrule(lr){9-10}\cmidrule(lr){11-12}\cmidrule(lr){13-15}\cmidrule(l){16-17}
Model & GPU & $G$ & SDV2 & Ours & SDV2 & Static & Dynamic & $\fout$ & $\Tstable$ & SDV2 & Ours & SDV2 & Static &
Dynamic & $\fout$ & $\Tstable$ \\
\midrule
1.3B & A100 & 2 & 19.0 & 20.1 & 2457 & 762 & 636 & 13.6 & 482 & 12.8 & 15.7 & 4942 & 1700 & 1396 & 11.8 & 1032 \\
 &  & 4 & 23.7 & 39.3 & 3245 & 568 & 477 & 29.8 & 468 & 22.8 & 30.4 & 6694 & 1524 & 1068 & 16.3 & 873 \\
 &  & 8 & 23.7 & 68.0 & 4566 & 605 & 504 & 68.0 & 504 & 22.9 & 57.2 & 8483 & 1497 & 1159 & 31.6 & 988 \\
\cmidrule(l){2-17}
 & H100 & 2 & 33.1 & 32.5 & 2284 & 480 & 401 & 22.9 & 332 & 24.2 & 26.6 & 4268 & 994 & 797 & 16.9 & 607 \\
 &  & 4 & 42.0 & 63.5 & 3035 & 411 & 347 & 63.5 & 347 & 39.9 & 50.2 & 6100 & 899 & 679 & 27.7 & 428 \\
 &  & 8 & 42.5 & 111.9 & 3788 & 362 & 363 & 78.9 & 326 & 41.1 & 93.7 & 7134 & 856 & 682 & 93.7 & 682 \\
\midrule
14B & A100 & 2 & 8.8 & 9.1 & 6834 & 1510 & 1377 & 5.7 & 1327 & 4.8 & 5.5 & 14182 & 4092 & 3720 & 3.1 & 3054 \\
 &  & 4 & 15.7 & 17.5 & 11162 & 1536 & 1287 & 6.7 & 926 & 7.9 & 10.6 & 22141 & 4329 & 3634 & 3.5 & 2818 \\
 &  & 8 & 21.1 & 33.0 & 12657 & 1599 & 1165 & 25.8 & 1098 & 18.0 & 19.6 & 25090 & 4999 & 3592 & 9.5 & 3182 \\
\cmidrule(l){2-17}
 & H100 & 2 & 16.9 & 17.4 & 6671 & 777 & 689 & 17.4 & 689 & 9.6 & 10.9 & 13313 & 2042 & 1822 & 6.4 & 1573 \\
 &  & 4 & 30.9 & 32.7 & 10496 & 788 & 676 & 13.2 & 561 & 15.5 & 20.3 & 21210 & 2207 & 1744 & 7.0 & 1341 \\
 &  & 8 & 36.6 & 55.6 & 11520 & 756 & 629 & 43.6 & 595 & 32.9 & 34.8 & 22887 & 2573 & 1803 & 19.8 & 1638 \\
 
\bottomrule
\end{tabular}
\end{table*}

Partitioning the whole chain keeps $\fout$ growing close to linearly with the GPU count in
every setting: from two GPUs to eight it rises $3.2$--$3.6\times$. StreamDiffusionV2
partitions only the DiT, so with 1.3B its $\fout$ stops growing at four GPUs: from four GPUs to
eight it gains at most $3\%$, and StreamPart's $\fout$ is up to $2.9\times$
StreamDiffusionV2's (eight A100s, $n{=}2$). With 14B, whose DiT dominates the
step, partitioning only the DiT keeps scaling, and StreamPart's $\fout$ is
$1.0$--$1.6\times$ StreamDiffusionV2's.

StreamDiffusionV2 delivers its first frames early and then stalls. It bootstraps a stream by
running the first five frames through the whole model before the pipeline starts. The
first frame appears $0.5$--$2.5$\,s after the start. Playback cannot
continue from it: the stream batch then fills from empty, and after a fixed number of steps
the block scheduler re-partitions the DiT and moves KV state, a rebalance stop of
$0.7$--$6.5$\,s with 1.3B and up to $21$\,s with 14B. By the no-rebuffering condition \eqref{eq:tstable}, stall-free playback can
start only $2.3$--$25$\,s after the start (Table~\ref{tab:main}, SDV2); StreamPart's
$\Tstable$ is $72$--$95\%$ lower in every cell.

Static partitioning removes StreamDiffusionV2's bootstrap and rebalance stop, which alone
lowers $\Tstable$ by $66$--$93\%$. Its startup is then only the pipeline filling from empty
under the steady partition, and StreamPart's startup planner plans that fill. Against static
partitioning, StreamPart lowers $\Tstable$ by a further $18\%$ on average. It lowers
$\Tstable$ in 23 of them, by $16$--$30\%$ with 1.3B and $9$--$30\%$ with 14B. The remaining cell, 1.3B at
$n{=}2$ on eight H100s, ends level ($363$ against $362$\,ms under static partitioning): its static startup, the shortest in
the table, leaves little to remove.

The last two columns per $n$ give each table's lowest-$\Tstable$ entry, which a stream takes when
its playback rate allows. Its $\Tstable$ is $14\%$ below that of the $\fmax$ entry on average
and up to $37\%$ below (1.3B on four H100s, $n{=}4$). In four cells,
the $\fmax$ entry also has the lowest $\Tstable$.

\subsection{The Plan Table, Measured}
\label{sec:eval:knobs}

\begin{figure}[t]
\centering
\includegraphics[width=\linewidth]{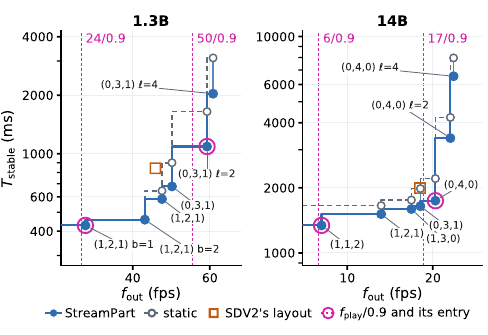}
\caption{The Pareto frontiers of two plan tables, H100 with $G{=}4$ and $n{=}4$. Each step
line gives the lowest $\Tstable$ among the entries with at least a given $\fout$. Points show their structure,
with $b$ and $\ell$ when not $4$ and $1$.}
\label{fig:frontier}
\end{figure}

The steady-state planner's candidates, each started under static partitioning, form a
plan table's base Pareto frontier (hollow circles in Fig.~\ref{fig:frontier}), which sets how far the
table reaches in $\fout$. The startup planner lowers each candidate's $\Tstable$ at the same
$\fout$ and so pulls the frontier down (filled circles). It lowers some entries more than others, so
the two frontiers need not hold the same entries: at 14B, $(1,1,2)$ is on the frontier only after
startup planning. Of a table's 48 candidates, six
(1.3B) and seven (14B) are on the table's Pareto frontier. The two ends of each frontier differ in structure. The entry of
Table~\ref{tab:main}, the highest-$\fout$ entry at $\ell{=}1$, has the encoder share a GPU
with DiT blocks ($E{=}0$) at $b{=}n$: $(0,3,1)$ for 1.3B and $(0,4,0)$ for 14B. The entry with
the lowest $\Tstable$ gives the encoder a GPU of its own: $(1,2,1)$ at $b{=}1$ for 1.3B and $(1,1,2)$ at
$b{=}n$ for 14B. From the entry of Table~\ref{tab:main} to the lowest entry, $\Tstable$ falls by $37\%$
(1.3B) and $23\%$ (14B), and $\fout$ by $45\%$ and $66\%$. Past the $\ell{=}1$ entries only a larger $\ell$ adds
$\fout$, at a steep price: $\ell{=}2$ adds $9$--$18\%$ to $\fout$ for $60$--$95\%$ more
$\Tstable$.

Dynamic partitioning lowers $\Tstable$ on every $b{=}4$ entry of the frontier, by
$9$--$35\%$. On the $b{<}n$ entries, a batch holds
at most two lanes, so the startup steps differ little from the steady steps and leave little
idle time to remove. The two 1.3B frontiers
therefore coincide at the low-$\fout$ end and separate towards the high-$\fout$ end.

Two streams per model illustrate the selection. On 1.3B, a stream at $24$\,fps (the line at $24/0.9$ in
Fig.~\ref{fig:frontier}) has several entries with $0.9\fout \geq \fplay$ (\S\ref{sec:eval:fidelity}) and takes
the one with the lowest $\Tstable$, $b{=}1$ with $(1,2,1)$. With one lane per forward,
the first chunks pass the DiT in shorter steps, and $\Tstable$ is $428$\,ms against
$679$\,ms on the entry of Table~\ref{tab:main}. A stream at $50$\,fps is beyond every
$\ell{=}1$ entry once the margin is applied and gets $\ell{=}2$ with $(0,3,1)$, $59.3$\,fps at
$1089$\,ms. On 14B, a stream at $6$\,fps takes $(1,1,2)$ at $1341$\,ms, and one at $17$\,fps takes the
entry of Table~\ref{tab:main} at $1744$\,ms.

The square is the partition closest to StreamDiffusionV2's layout in Fig.~\ref{fig:bubble} (top), under
static partitioning on StreamPart's runtime. Against it, the entry of Table~\ref{tab:main} has a $9\%$
higher $\fout$ and a $19\%$ lower $\Tstable$ on 1.3B, and a $10\%$ higher $\fout$ and a $13\%$ lower
$\Tstable$ on 14B.

\subsection{Planner Search}
\label{sec:eval:planner}

The startup planner runs with a pool of ten boundary sets per step and structure and a beam
of $24$ sequences plus four per structure. On the two Xeon Gold 5318Y CPUs, the steady-state planner
takes milliseconds per candidate. The startup planner takes from $1$\,s to $30$\,min per
candidate, more as the GPU count grows. A plan table of Fig.~\ref{fig:frontier} takes
$45$\,min on average. Enlarging the pool or the beam fourfold makes planning $2$--$3\times$ as
long and changes a plan's $\Tstable$ by at most $1.3\%$ (H100, $n{=}4$, four and eight GPUs).

\subsection{Planner Fidelity}
\label{sec:eval:fidelity}

The planner's model prices every plan from the profile alone. Against the measured values of
Table~\ref{tab:main}, its $\fout$ is within $-6$ to $+9\%$ and its $\Tstable$ within $-11$ to
$+5\%$. The $\Tstable$ errors are largest at eight GPUs, where the startup is longest and the
model's small underestimates of each step add up. Because the model can overestimate $\fout$
by up to $9\%$, the selection keeps a $10\%$ margin: an entry serves a stream only if
$0.9\fout \geq \fplay$.

\section{Related Work}
\label{sec:related}

\paragraph{Streaming video diffusion.} Causal video diffusion generates video
chunk by chunk~\cite{diffusionforcing,rollingdiffusion,causvid,selfforcing,selfforcingpp,rollingforcing}.
Systems run such models at real-time rates on one GPU, or with the DiT spread over several
GPUs and the VAE run apart from
it~\cite{apt2,magi1,talkingmachines,kreartime,longlive,streamdit,flowactr1,longlive2}.
StreamDiffusion and its successors run diffusion models as streaming
pipelines~\cite{live2diff,streamdiffusion,streamv2v,streamdiffusionv2}, and StreamPart
starts from StreamDiffusionV2's stream batch and pipeline. These
systems report a steady frame rate and at most a time to first frame. Scheduling streams
across a cluster by their playout slack~\cite{slackserve} works above StreamPart.

\paragraph{Parallel inference and pipelines.} Parallel diffusion inference produces one image or clip. It
overlaps GPUs with activations from the previous denoising
step~\cite{distrifusion,asyncdiff,pipefusion}, splits the sequence~\cite{usp,ringattention,xdit,dsp},
chooses a parallelism per request from a cost model~\cite{ddit,tetriserve,genserve,gfdit},
skips computation that consecutive steps share~\cite{teacache,pab}, prefetches layers
offloaded to host memory~\cite{chunkflow}, or splits the VAE over patches to fit in
memory~\cite{distvae}. A causal few-step model instead runs its chunks as a pipeline, and
StreamPart partitions its VAE along with its DiT. Pipeline
parallelism for training shrinks the fill's bubbles with micro-batches and by interleaving or reordering the work of
a fixed partition~\cite{gpipe,pipedream,megatronpp,zerobubble}; PipeDream~\cite{pipedream} and Alpa~\cite{alpa}
search that partition offline. DynaPipe~\cite{dynapipe} moves layers and their KV cache between the
stages of an LLM server as its load shifts. StreamPart moves boundaries and state through
the startup by a plan computed offline, since the startup's work is known in advance.

\section{Conclusion and Future Work}
\label{sec:conclusion}

StreamPart scales streaming video diffusion by partitioning the whole chain of encoder,
DiT and decoder across the GPUs, and starts a stream with a partition per startup step
that a planner computes offline. A plan table per GPU count and number of denoising steps
keeps the Pareto frontier of $\fout$ against $\Tstable$, and a stream takes, among the entries that meet its playback rate
with a margin, the one with the earliest stall-free stable start. Against StreamDiffusionV2, StreamPart improves throughput by up to $2.9\times$ and lowers
$\Tstable$ by $72$--$95\%$, and its startup plans alone lower $\Tstable$ by up to $30\%$ against a
static partition.

\paragraph{Future work.} The planner cuts the chain between whole DiT blocks; a block's attention and MLP are boundaries too, and finer cuts balance the steps more closely at the cost of a larger search space. The experiments run video to video; the design applies as it is to text-to-video and other autoregressive generators, whose chain has no encoder. Each GPU keeps the weights of every module it runs in any startup, switch or steady step, more than its steady segment. For larger models, the weights of modules a GPU runs only at startup can be moved in and out asynchronously, ahead of the steps that use them~\cite{chunkflow}. Sequence parallelism over the first chunks would cut the startup's steps further, but its communication cost put it behind static partitioning in our tests. The experiments stay within one node; across nodes, only the transfers at a node boundary take the slower link, and the planners price them from the profile.

\vfill   %

\bibliography{main}
\bibliographystyle{mlsys2025}

\section*{AI Usage Disclosure}
We used Claude (Anthropic) through the Claude Code agent. Writing: Claude drafted and edited
the paper's text from outlines and decisions written by the authors; the authors decided the
content and checked every statement and number. Figures: Claude wrote the plotting scripts
from the authors' data. Code: Claude wrote parts of the planners and the experiment harness
to the authors' specification, and the scripts that collect and summarize the measurements;
the authors reviewed the code and the results. Literature search: Claude helped find related
work; the authors read and selected every cited paper. The research problem, the design of
StreamPart and the experiment design are the authors'. All reported data are measured on
real GPUs or computed by the planners; none is generated by AI.

\end{document}